\documentclass[final,5p,times,numafflabel]{elsarticle}

\usepackage{amssymb}
\usepackage{amsmath}
\usepackage{stfloats}
\usepackage{hyperref}
\usepackage{graphicx}
\usepackage{subcaption} % Required for subfigures
\usepackage{float}
\usepackage{hyperref}
\usepackage{comment}
\hypersetup{
    colorlinks=true,
    linkcolor=blue,
    citecolor=blue,
    urlcolor=blue
}

\journal{Solid State Communications}

\begin{document}

\begin{frontmatter}

\title{Confined Space Annealing for high grade epitaxial  MoSe$_2$ grown on hBN}

\affiliation[Wars]{organization={Faculty of Physics, University of Warsaw},
            addressline={Ludwika Pasteura 5}, 
            city={Warsaw},
            postcode={02-093}, 
            country={Poland}}

%\affiliation[Jap]{organization={National Institute for Materials Science},
 %            addressline={1 Chome-1 Namiki},
  %           city={Tsukuba},
   %          postcode={305-0044  Ibaraki},
    %         country={Japan}}
             
\affiliation[JapTT]{
Research Center for Materials Nanoarchitectonics, National Institute for Materials Science, 1-1 Namiki, Tsukuba, 305-0044, Japan}

\affiliation[JapKW]{
Research Center for Electronic and Optical Materials, National Institute for Materials Science, 1-1 Namiki, Tsukuba, 305-0044, Japan}

\author[Wars]{T.\hspace{2pt}A.\hspace{2pt}Knap}\ead{t.knap@student.uw.edu.pl}
\author[Wars]{A.\hspace{2pt}K. Szczerba}
\author[Wars]{J.\hspace{2pt}Kucharek}
\author[Wars]{R.\hspace{2pt}Bożek}
\author[JapTT]{T.\hspace{2pt}Taniguchi}
\author[JapKW]{K.\hspace{2pt}Watanabe}
\author[Wars]{W.\hspace{2pt}Pacuski}\ead{Wojciech.Pacuski@fuw.edu.pl}
 %%T. A. Knap¹, A. Szczerba¹, J. Kucharek¹, R. Bożek¹, T. Taniguchi², K. Watanabe², W. Pacuski¹

\begin{abstract}
The introduction of hBN substrates for molecular beam epitaxy (MBE) of transition metal dichalcogenides (TMDs) has resulted recently in the growth of large area and high optical quality TMD  monolayers. However, ultra-high vacuum in MBE prevents the effective supply of selenium, especially in high temperatures, which leads to a high density of chalcogen vacancies in the material. To reduce vacancy density and obtain good optical properties, high-temperature annealing within atomic flux of chalcogen is typically performed at the end of MBE growth, still in ultra-high vacuum. Here we present a study of alternative methods including an approach termed Confined Space Annealing (CSA). In this method, post-deposition annealing is performed outside the MBE, in moderate vacuum, without a continuous supply of chalcogen elements. Thanks to the CSA approach and the use of high-quality hBN substrates, we produced MoSe$_2$ monolayers with highly intense photoluminescence and low full width at half maximum down to approximately 12 meV when measured at helium temperatures. We compare CSA to other annealing methods, and we conclude that it is particularly efficient in merging monolayer grains to form continuous monolayers, as revealed by atomic force microscopy. Crucially, the optimized CSA process significantly reduces the required processing time vastly minimizing the consumption of elemental selenium and liquid nitrogen. 
It opens route to definitively eliminate the chalcogen vacancy problem in ultra-high vacuum growth of TMDs.

\end{abstract}


\end{frontmatter}

\section{Introduction}

Two dimensional transition metal dichalcogenides (TMDs) offer a diverse range of physical properties, acting as semiconductors, superconductors, metals, or topological insulators \cite{wang2012electronics,Cao_2015,chen2016optoelectronic}. For applications in optoelectronics, the most promising are monolayers of semiconductor TMDs, such as $\text{MoS}_2$, $\text{WS}_2$, $\text{MoSe}_2$ or $\text{WSe}_2$ \cite{RossNatNano2014}. When thinned down to the monolayer limit, such TMDs undergo a transition from indirect bandgap to direct bandgap \cite{Mak2010,Splendiani2010}, yielding exceptional light-matter interactions \cite{Chernikov2014} and robust optical absorption and photoluminescence. 
%A defining feature of these 2D semiconductors is their remarkably strong Coulomb interaction, which gives rise to tightly bound excitons with binding energies on the order of hundreds of meV, much larger than in bulk semiconductors \cite{Chernikov2014}.

Currently, the most advanced physical experiments heavily rely on high quality TMDs obtained by exfoliating monolayer flakes from bulk crystals \cite{panasci2025gold,exfoliation_progress,namgung2015influence}. While mechanical exfoliation yields excellent material quality, it is fundamentally limited for scalable applications \cite{exfoliation_progress, NovoselovScience2016}. Direct growth methods, such as chemical vapor deposition (CVD) \cite{LeeAM2012,LingNL2014,KangN2015}, atomic layer deposition (ALD) \cite{ALD2014N,ALDGroven2018}, and molecular beam epitaxy (MBE) \cite{Shimada_JSAP_1990,Zhang2014NN,Dau_APL_2017,Poh_ACSNano_2018},
%do rozwazenia: \cite{Shimada_JSAP_1990,Ohuchi_JAP_1990,Xenogiannopoulou_Nanoscale_2015,Liu_2D_2015,Zhang_NC_2016,Vishwanath_JMR_2016,Roy_ACSAMI_2016,Onomitsu_APE_2016,Chen_ASCNano_2017,Dau_APL_2017,Nakano_NL_2017,Fu_JACS_2017,Wei_Nano_2017,Poh_adma2017,Vishwanath_JCG_2018,Jeong_PRB_2018,Poh_ACSNano_2018,Dau_APL_2019}
have been rapidly advancing to enable the production of large-area, homogeneous monolayers.

Despite the considerable scalability of above methods, as-grown monolayers frequently require post-growth treatment to approach the quality of mechanically exfoliated samples. CVD grown monolayers display superior optical quality typically when being mechanically encapsulated in hexagonal boron nitride (hBN) \cite{Shree_2D_2019,Delhomme_APL_2019}, similarly to TMD structures exfoliated from bulk and encapsulated in hBN\cite{Ajayi_2017,encapsulationhBN,method_rev}.
For large area applications, it is impossible to use mechanical exfoliation and transfer, therefore, alternative manufacturing methods are under development.

Instrumental for improvement of optical properties in TMD epitaxy is use of hBN substrates \cite{NanolettersWP,Ludwiczak2021,Vergnaud2024,Ludwiczak2024,Kucharek2025} and high temperature annealing with constant chalcogen supply as a last processing step reducing the density of chalcogen vacancies \cite{NanolettersWP,ChenWan_Toward,rekrystalizacja,TempWY,KUCHAREK2023107550}. However, commonly used open structure annealing faces limitations of annealing temperature. The higher the temperature, the higher selenium flux required to achieve a stoichiometric compound on the substrate. It is particularly difficult in low pressure methods as MBE and leads to high elements consumption. 

\begin{figure}[t]
    \centering
    \includegraphics[width=0.50\textwidth]{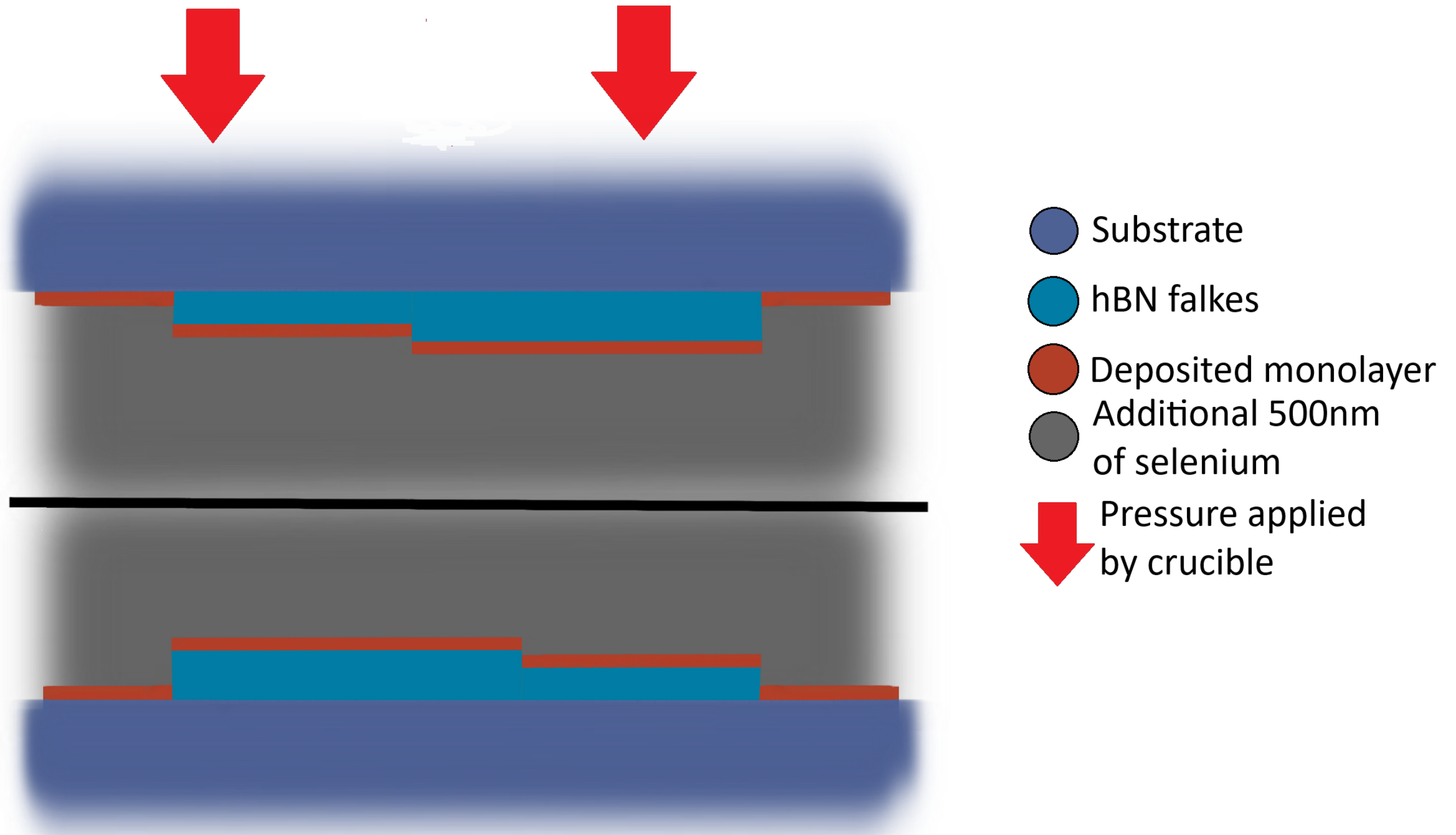}
    \caption{Schematic of samples prepared for annealing in CSA configuration.}
    \label{Schemat}
\end{figure}

An alternative approach to open structure annealing is Confined Space Annealing (CSA)\cite{Tessarek,Lin2026CSA} that suppresses material loss and enables structural reorganization. CSA can be realized by a simple face to face sample arrangement where two TMD layers are placed in close contact, directly facing each other, as shown in Fig. \ref{Schemat}. In this configuration, the samples are held together so far by gravitational force, creating confined interspace estimated to be in the sub micrometer range.

In this work, we apply the CSA methodology to MoSe$_2$ monolayers grown by MBE on hBN substrate. We evaluate CSA viability as more scalable and efficient alternative to in situ MBE annealing within atomic flux of selenium. Our results demonstrate that this approach achieves excellent optical and structural properties,  comparable to those obtained via conventional methods, while requiring only a fraction of the processing time and resources. 
%[to ewentualnie można dac w innym miejscu, nie tu. Ale i tak nie jest do konca prawda, trzeba by zmienic, wiec lepiej nie dawac zupelnie] Furthermore, we have refined the standard CSA technique. Sudden increase in selenium vapor pressure between the samples causes their relative displacement, which we eliminate by applying a weight on the top of the stack. This way, we are allowed to use higher temperature ramp rate and time required to complete the process is dramatically shortened. 

\section{Sample preparation}

\subsection{Sample growth}

The studied layers were fabricated using a dual-chamber SVT Associate molecular beam epitaxy system. Growth was performed in a chamber dedicated to II-VI semiconductors: selenides and tellurides. The starting substrates were <100> $\pm$ 0.5$^\circ$ silicon wafers 300$\pm$25 $\mu$m thick with 90 nm of SiO$_2$. Wafers were p-doped, with resistivity of 0.01-0.02 $\Omega\cdot$cm. The SiO$_2$/Si substrate was cleaned in ultrasound cleaner, using acetone, isopropyl alcohol and de-ionized water. Next, hexagonal boron nitride (hBN) flakes exfoliated  from bulk crystal \cite{TANIGUCHI2007525}, were transferred onto the SiO$_2$/Si to serve as target substrate for transition metal dichalcogenide growth.

Growth of the monolayer MoSe$_2$ was performed in an ultra-high vacuum chamber with a pressure of $\leq 1 \times 10^{-9}$ Torr. Molybdenum was supplied using an e-beam source with a Mo rod, 6 mm diameter, 35 mm length and purity 99.995\%. Selenium with purity 99.9999\% was supplied using Knudsen cell. Prior to deposition, substrate was thermally outgassed in-situ at 800 $^\circ$C for 10 minutes to remove surface adsorbates. For the epitaxial growth sequence, the substrate temperature was stabilized at 300 $^\circ$C. The Se and Mo fluxes were calibrated to maintain a Se rich environment with a Se flux corresponding to growth rate of approximately 400 nm/h (calibrated for room temperature substrate), Mo growth rate at app. 0.3 nm/h, giving Se:Mo ratio of app. 1000:1. The MoSe$_2$ monolayer was deposited over a period of 25 minutes. Next, the Mo shutter was closed, and the sample was cooled to enable deposition of Se.

Amorphous Se was deposited at 40$^\circ$C, with a continuous selenium flux. Deposition was assisted by measuring the in-situ optical reflectance, which led to the conclusion that Se layer thickness was 550~nm. Layer of Se was deposited to ensure that every subsequent post-processing method had sufficient amount of selenium available.

\subsection{Post-processing}

The prepared sample was than subjected to different types of post processing methods. The quarter of 2" wafer has been cleaved into smaller pieces. Only one of them was not subjected to any additional post processing, but instead was brought back into the MBE and at 300$^\circ$C (the same as the growth temperature) the additional layer of selenium was sublimated. This sample has been designated as "as grown" and served as references sample used for evaluating results of post processing.

\subsubsection{Annealing within atomic flux (WAF)}

A 1$\times$1~cm$^2$ cleaved portion of the initial sample was reintroduced into the MBE chamber and heated to 800~$^\circ$C. Simultaneously, a selenium was supplied from a Knudsen cell with 4.5 times higher flux in respect to the growth of MoSe$_2$, equating to 2~$\mu$m/h. The sample was annealed in selenium-rich environment for 1.5~hours, so the sample is similar to already reported MBE MoSe$_2$ grown on hBN \cite{NanolettersWP}.

\subsubsection{Confined space annealing (CSA)}

After removing the sample from the MBE system (still with additional layer of selenium on top) it was cleaved into $1\times0.5$~cm$^2$ rectangular specimens. To achieve the confined space annealing (CSA) geometry, two such specimens were stacked in a face-to-face configuration. To ensure physical contact and maintain a sub-micrometer confined interspace, an aluminium oxide crucible weighing 123 g was placed on top of the stack to act as a mechanical weight.

The stacked assembly was then transferred into a Carbolite GERO Verder TF1-1200 chemical vapour deposition (CVD) furnace. The furnace tube was evacuated to a vacuum level of 8$\times$10$^{-6}$. The system was heated to a target temperature of 800~$^\circ$C at a ramp rate of 50~$^\circ$C/min.

The samples were held at this temperature for a highly abbreviated time of 5 minutes. During this step, the physical confinement trapped the desorbing selenium atoms, creating a self-sustaining localized vapour pressure that drove MoSe$_2$ recrystallization and vacancy filling without requiring a continuous external chalcogen flux. Following the annealing period, the CVD furnace was cooled to room temperature.

\subsubsection{Open annealing (OA)}

For this configuration, which served as a reference to isolate the purely thermal effects on the material, the sample was introduced into the aforementioned CVD furnace and placed on top of an aluminium oxide crucible lid. The sample was positioned with the epitaxial layer facing upward, without any physical confinement or cover. The furnace chamber was evacuated to a base pressure of 8$\times$10$^{-6}$ Torr using a turbomolecular vacuum pump and then it was heated to the temperature of 800$^\circ$C at a rate of 50~$^\circ$C/min. The sample was annealed in the open configuration for 5 minutes. Following the 5 minute dwell time, the furnace was cooled to room temperature. The evaporated selenium dispersed throughout the system and was continuously evacuated by the vacuum pump, leaving the sample without a localized overpressure to prevent chalcogen vacancy formation. The large open volume of the chamber promoted rapid, uninhibited desorption of selenium at this elevated temperature.
%tutaj poprawione brzmi prawie ok ale cos tu lekko nie gra plus chyba jednak zamiast pipe warto zostawic chamber
\subsubsection{Low volume annealing (LV)}

The sample was placed inside a small aluminium oxide crucible and covered with a tight lid to physically enclose the specimen. The closed crucible was then loaded into the CVD furnace. Similar to the open annealing procedure, the furnace chamber was evacuated to a base pressure of 8$\times$10$^{-6}$ Torr as in 2.2.3. The system was heated at a rate of 50~$^\circ$C/min to a target temperature of 800~$^\circ$C, where it was held for 5 minutes, and next the furnace was cooled to room temperature before the sample was extracted.  By enclosing the sample within the crucible, the low-volume configuration was designed to partially restrict the expansion of the volume available to the desorbing selenium. While this enclosure offered higher vapour confinement than the fully open annealing geometry, the diffusion of selenium vapour stays less limited then in CSA approach.

\subsubsection{Rationale for annealing procedures}

The distinct post-processing methods described above are implemented to systematically investigate the effect of selenium vapour confinement on the MoSe$_2$ monolayers' properties. In this experiment, the as-grown MoSe$_2$ monolayer serves as the baseline to evaluate the effects of subsequent treatments. The in situ high temperature annealing in selenium flux using MBE reactor serves as a reference for this work, representing the already established step for high quality TMDs growth \cite{NanolettersWP, ChenWan_Toward}.  The elevated temperature promotes the recrystallization of the MoSe$_2$ monolayers, compensating for crystalline imperfections introduced during the initial epitaxial growth. Furthermore, the continuous selenium overpressure ensured that chalcogen vacancies, either pre-existing from the growth phase or thermally induced by the high annealing temperatures, are at least partially filled, yielding highly crystalline, large area monolayers.

The subsequent ex situ procedures were designed to progressively increase the physical confinement of the desorbing selenium vapours. "Open annealing" serves as a purely thermal reference, allowing the uninhibited desorption of selenium into the large volume of the furnace chamber. Next, "low volume annealing" was introduced to test whether partially restricting the expansion volume within a standard closed crucible is sufficient to maintain a localized chalcogen overpressure. Finally, the "confined space annealing" (CSA) configuration was applied to verify if the extreme sub-micrometer restriction, achieved by heavily pressing the samples together face to face, is required to successfully trap the desorbing atoms and drive recrystallization without an external flux.

\subsection{Temperature dependent series}

The annealing temperature of 800$^\circ$C used in the previous series was set in accordance with previously optimised growth including annealing with atomic flux \cite{Raczynski2025}. However, in principle, such an optimal temperature could be very different for the CSA method. To check this, a second series of samples was prepared following the exact same initial deposition steps outlined in the "Sample growth" section. Following the growth phase, the samples were annealed using the previously discussed CSA configuration. The experimental procedure remained identical to the first CSA series, with the sole exception of the applied target temperature. For this specific series, the samples were annealed at various temperatures ranging from 700$^\circ$C to 900$^\circ$C with 50$^\circ$C to evaluate the thermal effects on the resulting monolayers.

To check also effect of dynamics in CSA method, we prepared also a pair of samples, with two different ramp rates for annealing: 20~$^\circ$C/min (slower) and 50~$^\circ$C/min (the fastest available on current set-up and used in other processes).

\section{Measurements}

The first series of samples, concerning the various post-processing methods, was initially characterized using atomic force microscopy (AFM).
This was done to compare the structural integrity of the monolayers as well as their level of coverage on the hBN flakes. We used a Bruker Icon
Dimensions microscope with a Nanoscope VI controller. Peak force tapping mode with a ScanAsyst-Air probe was employed.
%These measurements were performed on every sample shortly after the process, except the open-annealed one, as the monolayer was expected to be completely degraded due to the high temperature combined with the lack of selenium confinement.
Subsequently, each sample was cooled to 10\hspace{2pt}K to measure photoluminescence spectra (PL). PL was excited by 532 nm laser with 0.5 mW power. These measurements were conducted to evaluate the optical properties of the samples, since PL intensity serves as a strong indicator of the density of chalcogen vacancies within the crystal structure \cite{mahjouri2016tailoring}. The second series of samples, focused on the temperature dependence of the process, was subjected exclusively to PL measurements at 10\hspace{2pt}K.

%\begin{figure}[h]
%    \centering
%    \includegraphics[width=0.50\textwidth]{SE0024D_800C.0_00005_maska_powierzchni.pdf}
%    \caption{Exemplary AFM images showcasing monolayer coverage of samples throughout the experiment. This example contains CSA treated sample with masks highlighting areas without deposited material and with one monolayer of material.}
%    \label{afm_maski}
%\end{figure}

\section{Results}

\subsection{Comparison of post-processing methods}

\begin{figure}[t]
    \centering
    \includegraphics[width=0.50\textwidth]{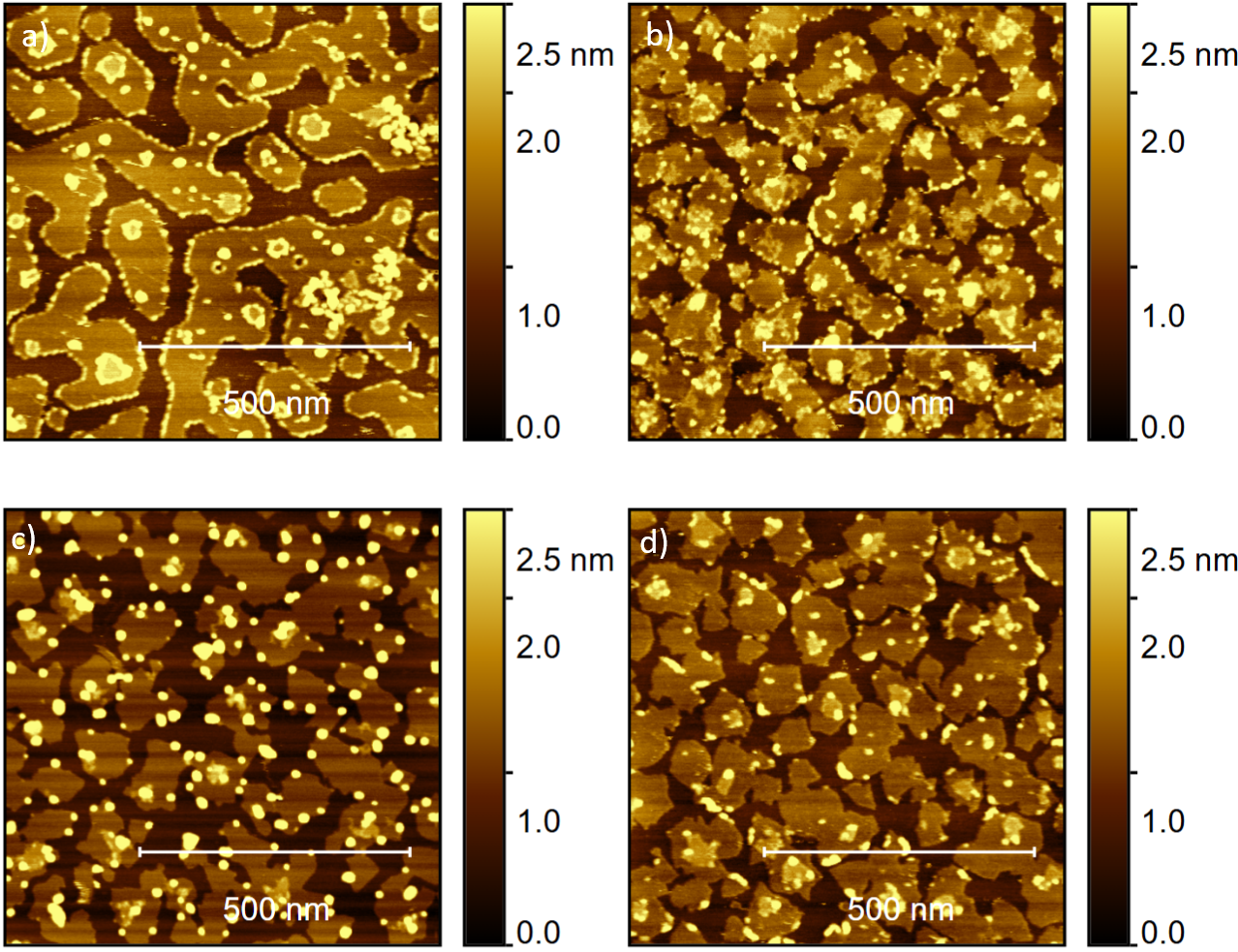}
    \caption{Comparison of AFM surface imaging of samples subjected to different annealing conditions: (a) Confined Space Annealing (CSA), (b) WAF annealing, (c) low-volume annealing, (d) unannealed sample.}
    \label{afm}
\end{figure}

Figure \ref{afm} presents the structural impact of the different annealing methods on the surface properties characterized using AFM. The grain structure of MoSe$_2$ grown on hBN is well resolved. The surface is dominated by the first monolayer grains, which cover about 60\% of the total area. Between grains, there is very flat hBN surface not covered by MoSe$_2$, about 30\% of the total area. On top of MoSe$_2$ there are particles or bilayer grains, togheter about 10\% of the total area. There is no third or higher layers of MoSe$_2$.

Grain structure of the unannealed sample (Fig. \ref{afm}d), low volume-annealed sample (Fig. \ref{afm}c), and  WAF annealed sample (Fig. \ref{afm}b) is quite similar, indicating that recrystallisation occurred only to a limited degree%%h-physrev3.bst. However, in the CSA-treated sample (Fig. \ref{afm}a), the monolayers tend to form larger grains with greater spacing between them compared to other samples. Therefore, the CSA method promotes recrystallization, merging of grains and it can be considered as helpful in obtaining continuous monolayers.
For all annealing methods, we observe only a minimal amount of a second layer, but we also observe decorations of monolayer grains by additional material. Such decorations are different for different methods. The cleanest surface is observed for the unannealed sample. In the CSA-treated sample, decorations appear in the form of chains on the top edges of the monolayer grains. In the low volume-annealed sample, decorations are larger, and they are also on edges, but they do not form chains. In the WAF annealed sample, decorations are chaotically distributed on monolayer grains. From these observations, we conclude that decorations are formed from material removed from grains during annealing and transported over a distance of tens of nm.
%tu jest notka do slowa decorations - idk czy zmieniac brzmi dziwnie z proponowanymi cos trzeba wymyslec

\begin{figure*}[t!]
    \centering
    \includegraphics[width=0.9\textwidth]{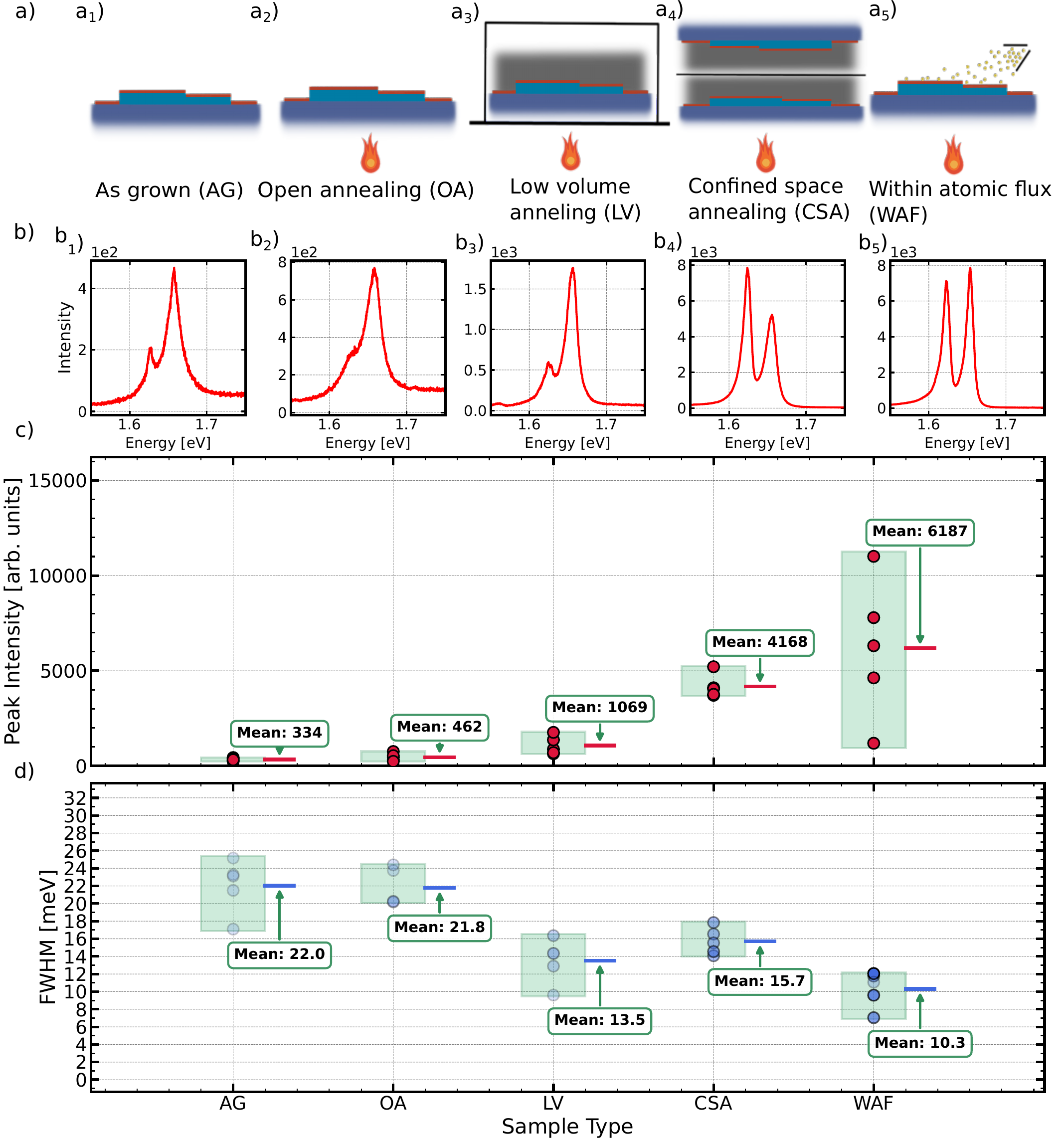}
    \caption{Showcase of different annealing methods, applied to the same sample i.e. epitaxially grown MoSe$_2$ on hBN on silicon wafer. a$_{1-5}$) Schematic view of applied annealing method. In numerical order: as grown sample without any post-processing, open annealing so annealing in large volume for sample size, low volume annealing in wich sample is enclosed in container, in our case small crucible, confined space annealing where two identical samples with additional selenium deposited on top of each other are stacked together facing each other and pressed down than heated and finally annealing within atomic flux in witch the sample is simultaneously heated and subjected to constant stream of additional selenium. b$_{1-5}$) Exemplary spectra for every corresponding annealing type measured at 10\hspace{2pt}K c) Intensity of photoluminescence neutral exciton peaks for every annealing type also at 10\hspace{2pt}K, green rectangles show the range of collected results, on the right red lines indicate average intensity for each annealing. d) Analogues graph of full width at half maximum (FWHM) for every annealing type. Opacity of data point corresponds to normalized intensity of neutral excitons.}
    \label{Pojedynczy_wafer}
\end{figure*}

The optical properties of first sample series were assessed through low-temperature photoluminescence measurements presented in Figure \ref{Pojedynczy_wafer}. Each post-processing method is schematically depicted in the first row (Fig. \ref{Pojedynczy_wafer}a), with exemplary spectra shown in the second row (Fig. \ref{Pojedynczy_wafer}b) for the spectral region of excitonic resonances. Comparison with established literature \cite{Wierzbowski_SR_2017} on MoSe$_2$ indicates that the peak at higher energy (1.65\hspace{2pt}eV) is the neutral exciton, and at lower energy (1.62\hspace{2pt}eV) is charged exciton (trion) of MoSe$_2$. Besides the sample treated by open annealing, exciton and trion are well resolved and separated by more than their linewidths. But even in open annealed sample, presence of trion line is evident.
%tutaj wspomnieć o tym ze rozdzielenie nie jest oczywiste bez hBN pochwalic sie nanoletters i tym ze to praktyczne zastosowanie

Relative intensity of exciton and trion peaks changes with post-processing methods. Trion is weaker than neutral exciton for the as-grown sample and for open and low-volume annealing. In WAF annealed sample, peaks have almost equal intensity, and for CSA-method trion is a stronger peak. 

The third row (Fig. \ref{Pojedynczy_wafer}c) shows intensity of neutral exciton luminescence measured for various spots on each sample meaning various hBN flakes below MoSe$_2$. High differences between spots on a sample originate from the fact that PL intensity strongly depends on interferences induced by hBN flakes, (see ref. \cite{Raczynski2025} for detail study of this effect), changing PL intensity by more than an order of magnitude. Therefore, several different spots should be studied for each sample to conclude about PL intensity, as shown in (Fig. \ref{Pojedynczy_wafer}b).

Mean value of PL intensity is systematically changing depending on the annealing process. The weakest PL is for the unannealed and open-annealed samples, and it is higher when confinement in annealing gets tighter. The highest PL intensity was obtained by WAF annealing, but with large variance of luminescence across the sample. This confirms that both annealing and vapors of selenium are instrumental for achieving high PL intensity.

Full width at half maximum (FWHM) for the exciton line is shown for various samples in (Fig. \ref{Pojedynczy_wafer}c). The lowest values of FWHM, so the narrowest exciton lines, are observed for WAF annealing. Slightly broader exciton lines are observed for CSA and low volume annealed sample. The broadest exciton lines are observed for unannealed and open-spaced annealed samples. 

Those results demonstrate that the CSA method yields significant improvements compared to unannealed samples or samples annealed in vacuum, though it has not yet reached the performance of the established in situ  annealing technique with continuous flux of Se. High PL intensities have been achieved, however the intensity is still lower than that of an optimized WAF annealed sample, and the spectral linewidths are broader. 

%In contrary to WAF, CSA is relatively new but promising technique that with further optimization can substitute WAF being at the same time more time-efficient and economical.
%time-effective?

\begin{figure*}[t!]
    \centering
    \includegraphics[width=0.9\textwidth]{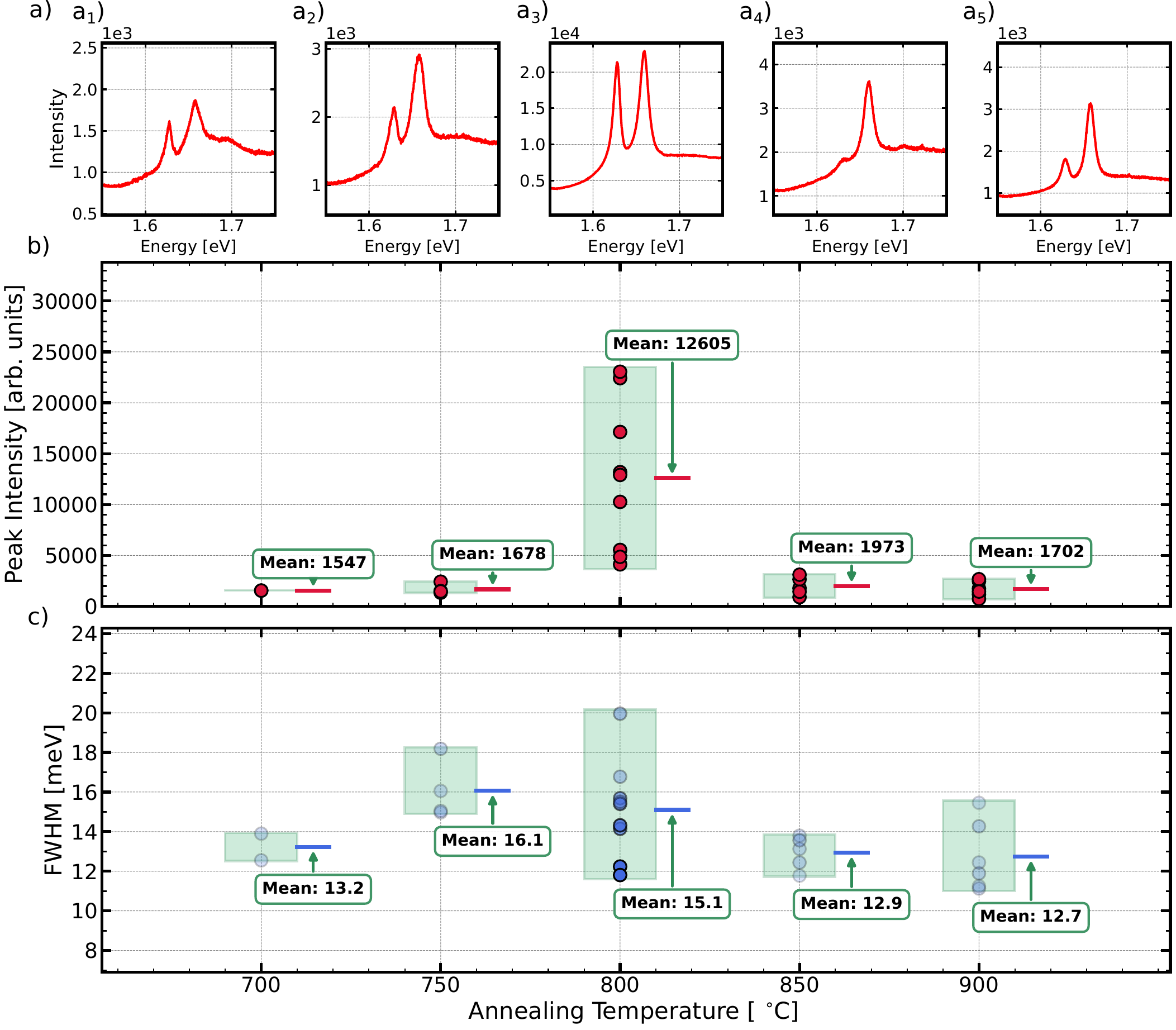}
    \caption{Showcase of different annealing temperatures for the Confined Space Annealing (CSA) method, applied to epitaxially grown MoSe$_2$ on hBN on silicon wafers. a$_{1-5}$) Exemplary photoluminescence spectra for every corresponding annealing temperature, measured at 10\hspace{2pt}K, in numerical order 700$^\circ$C, 750$^\circ$C, 800$^\circ$C, 850$^\circ$C, 900$^\circ$C. b) Intensity of photoluminescence neutral exciton peaks for every annealing temperature also at 10\hspace{2pt}K, green rectangles show the range of collected results, on the right red lines indicate average intensity for each temperature. c) Analogous graph of neutral exciton full width at half maximum (FWHM) for every annealing temperature. Opacity of data point corresponds to normalized intensity.}
    \label{Temperatury}
\end{figure*}

\subsection{Effect of CSA annealing temperature}

Figure \ref{Temperatury} presents the sample series focused on the temperature range in which the samples were annealed, set between 700$^\circ$C and 900$^\circ$C. %We successfully produced high quality samples across this range, with optimal optical properties observed at approximately 800$^\circ$C. This aligns with our previous best results for CSA and established WAF annealing method.
Panel (a) shows exemplary spectra of measured samples. Most tested annealing temperatures result in samples with well resolved exciton and trion peaks. Exciton peaks were consistently observed at 1.65\hspace{2pt}eV. While charged excitons were not measurable at every point, when observed, they appeared at approximately 1.62\hspace{2pt}eV. The PL intensity of the measured samples shows a clear maximum for annealing at 800$^\circ$C, with a mean intensity nearly an order of magnitude higher than at other annealing temperatures. Although there is a large disparity between the best- and worst-performing point at this temperature, even its least intense point exhibit stronger luminescence than those annealed at any other temperature. The FWHM is somewhat broader at 800$^\circ$C, however, it is worth noting that measurement points with higher PL intensity consistently exhibited narrower FWHM values. 

The best-performing sample annealed at 800$^\circ$C achieved a full width at half maximum of approximately 12\hspace{2pt}meV for its brightest points, accompanied by very strong photoluminescence. There remains some variance in their PL intensity and FWHM, which is most likely due to differences in hBN flake thicknesses, uneven crucible pressure, or slight temperature gradients.

Therefore, we conclude that there is no significant difference between the optimal annealing temperature for CSA and WAF methods, and it is close to 800$^\circ$C.

\begin{figure}[t]
    \centering
    \includegraphics[width=0.50\textwidth]{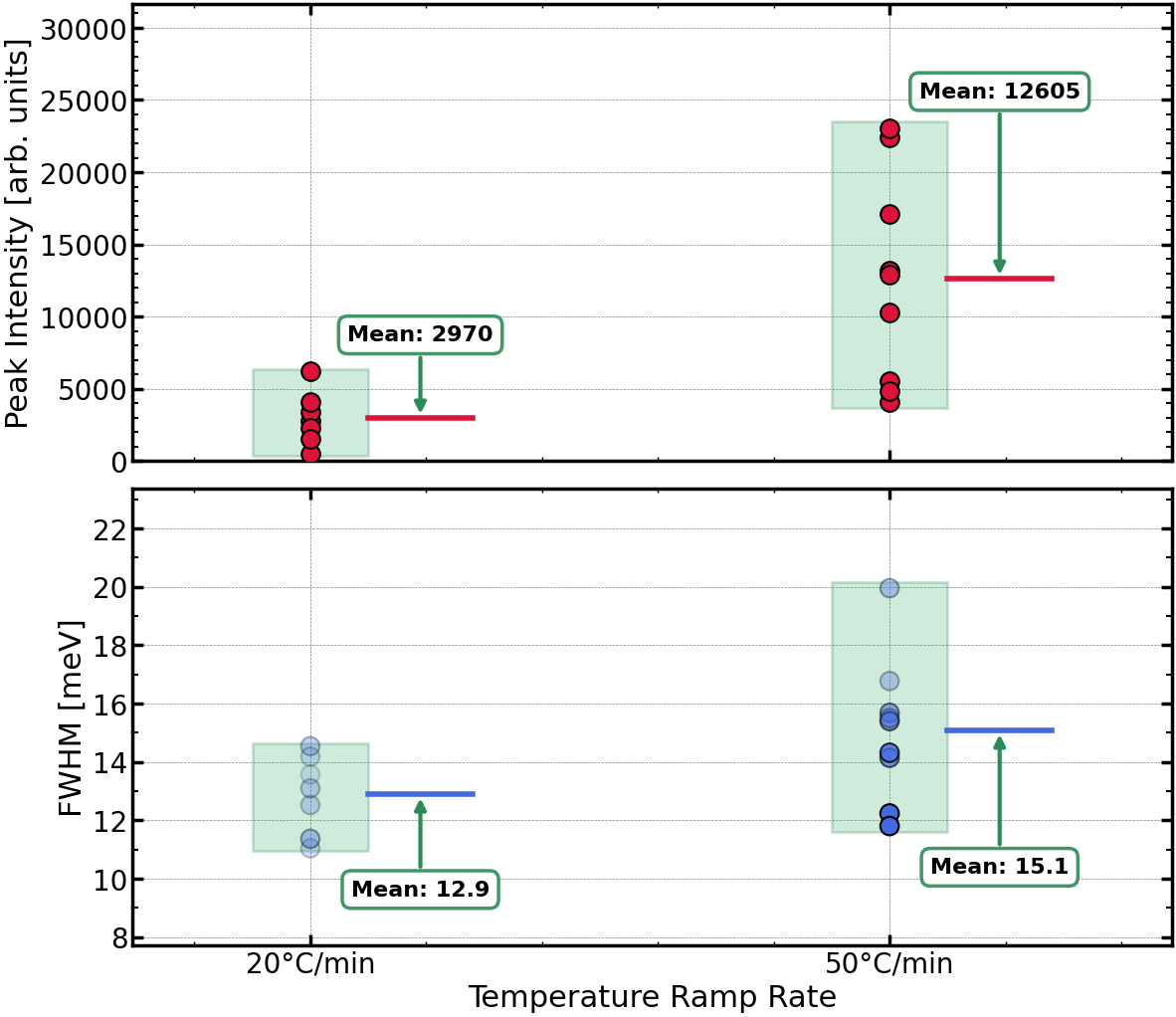}
    \caption{Comparison of a) Peak intensity and b) FWHM of neutral exciton for samples, of samples annealed with CSA methodology at two different temperature ramp rates. 50~$^\circ$C/min is a standard rate used in this work and the same time it is the fastest rate available in this furnace. 20~$^\circ$C/min is a slower rate, making the whole process longer, but apparently leading to weaker PL. Opacity of FWHM points corresponds to the intensity of that point.}
    \label{RampRate}
\end{figure}

Finally, Fig \ref{RampRate} shows a comparison of two samples annealed with CSA method, at the same temperature of 800$^\circ$C, but heated with various ramp rates of 20~$^\circ$C/min and 50~$^\circ$C/min. The latter one was the fastest available in the used system, and it was a value used in all the other annealings reported in this work. It results in slightly broader exciton lines, but first of all, PL intensity is approximately an order of magnitude higher than in the case of sample annealed with a slower ramp rate. %This is in agreement with our previous unsuccessful attempts to perform very slow and long CSA annealings. - to nie jest pokazane w artykule

\section{Discussion}

The optical quality of transition metal dichalcogenide monolayers is limited by the density of chalcogen vacancies, which act as non-radiative recombination centers \cite{mitterreiter2021role, khalid2024deep} and in the case of their high density, lead to the formation of inversion domains \cite{Komsa2017}. Other mechanism resulting in formation of such domains is placing additional transition metals on surface of TMDs \cite{Coelho2018}. On the border of inversion domains, there are lines rich in transition metals, so called twin grain boundaries \cite{Ma2017MetallicTG} or mirror twin boundaries \cite{zhu2022imaging}, with a close to zero-energy gap, destructive for excitonic photoluminescence. Analysis of AFM images, where annealing results in the appearance of additional material on top, suggest that unanealed samples are dominated by inversion domains, and only due to annealing, additional Mo atoms are removed from the monolayer and appear on the surface in form of particles combining Mo and Se elements. In contrast, in the case of chalcogen vacancies, we would expect only adsorption of chalcogen to vacant places. Hypothesis on high density of inversion domains is supported by scanning transmission microscopy measurements of MBE TMDs grown on conductive substrates \cite{Ma2017MetallicTG,KUCHAREK2023107550}.
%tu trzeba będzie jeszcze spojrzeć

In any case, our findings demonstrate that Confined Space Annealing successfully mitigates issue of missing chalcogen without relying on the continuous selenium flux required by traditional in situ methods. While the CSA-treated samples exhibit highly intense photoluminescence and a narrow FWHM down to around 12 meV, the spectral linewidths are still slightly broader than those for WAF. We assigned this to the fact that annealing under chalcogen flux can be performed for a long time, even several hours, if consumption of chalcogen material is not an issue. In contrast, CSA is a dynamic process, which should end before chalcogen atoms leave the confined space, and our experiments suggest the duration time in range of minutes rather than hours. More significant confinement or higher pressure, could potentially keep chalcogen atoms longer close to the surface, extending time and efficiency of annealing.

Aside from optical properties, the most important advantages of the CSA method compared to other annealing methods are recrystallization and an increased tendency for grain merging. This is likely related to enhanced atomic mobility. We suspect that at the very beginning of CSA, selenium melts before sublimation and these selenium droplets facilitate the atomic mobility in contrast to vacuum annealing. In confined space, droplets can survive to relatively high temperatures, while in other methods, sublimation dominates on early stages, probably even before melting at about 220$^\circ$C.

Ultimately, the practicality of the CSA methodology represents a major step forward for large-scale 2D material processing. By reducing the necessary processing time from roughly 1.5 hours down to 5 minutes, and dramatically lowering the consumption of elemental selenium and liquid nitrogen, CSA offers an efficient, scalable alternative to conventional ultra-high vacuum post-processing.

%By correlating the photoluminescence (PL) spectra with our structural atomic force microscopy (AFM) imaging, this spectral broadening can be attributed to residual, unevaporated material agglomerating on the top edges of the monolayer grains.
Interestingly, our control experiments revealed an unexpected robustness in the MoSe$_2$ lattice. While the open annealed reference sample was initially expected to be completely degraded by the 800$^\circ$C temperature, it still yielded measurable PL emission. This suggests that the open annealing process is not entirely destructive, at least when it is short enough, and suggest that MoSe$_2$ is more temperature resistant than previously thought.

The structural integrity of the monolayer can be further inferred by analyzing the dynamics and relative intensity of neutral and charged excitons (trions). Trions exhibit significantly longer lifetimes than neutral excitons, which proportionally increases their probability of encountering and recombining nonradiatively \cite{kim2022free}. Therefore, a pronounced trion intensity serves as a sensitive probe for low defect density. As demonstrated in (Fig. \ref{Pojedynczy_wafer}b), the robust trion emission from the CSA sample indicates a higher degree of crystalline quality, readily comparable to the WAF. % This means, however, that MBE samples are relatively far from the neutrality point, even if spectra reveals weak trion peaks compared to neutral exciton peaks. - tez nie wiem co 

%Interestingly, our illustrative data suggests that a high temperature ramp rate does more than just expedite the process. It actually favors better sample quality, as shown in Figure \ref{RampRate}. While one might assume a slower, more gradual heating profile would be beneficial, lower ramp rates yielded inferior results. This indicates that rapidly heating the samples to the target temperature, combined with a short 5-minute annealing duration, drives highly effective structural reorganization and vacancy filling. However, the very confinement that traps the selenium vapour also prevents the excess material from fully escaping in this short timeframe. A promising and highly practical route to resolve this would be a hybrid approach: initially using CSA to heal the lattice, followed by a secondary, low-temperature open annealing step. This would allow the residual surface material to safely sublimate without providing enough thermal energy to recreate vacancies in the monolayer.

\section{Conclusions}

In this study, we investigated confined space annealing as an alternative post-growth treatment for  MoSe$_{2}$ monolayers grown epitaxially on hBN substrates. By utilizing a face-to-face sample configuration, we effectively confined the desorbing selenium, creating a local overpressure that eliminated the need for continuous chalcogen fluxes. Our comparative analysis demonstrated that the CSA method achieves structural and optical quality comparable to previously used in situ annealing, with optimal performance observed at an annealing temperature of approximately $800^{\circ}$C. Crucially, the optimized CSA process significantly reduced the required processing time from roughly two hours to just five minutes, while vastly minimizing the consumption of resources like liquid nitrogen and elemental selenium. CSA method also appears to be particularly helpful in merging monolayer grains to form continuous monolayers.

%Despite these highly encouraging results, our initial testing revealed that CSA-treated samples retained a greater amount of residual, unevaporated material on the surface, which contributed to broader photoluminescence linewidths. This indicates a clear scope for optimizing the annealing time. While the current short duration is highly efficient, a slightly longer annealing period could potentially facilitate the complete desorption of this excess material. Alternatively, implementing a secondary, open low temperature annealing step post CSA could serve as an effective method to safely clear the residual material without degrading the crystalline structure of the monolayer.

Future iterations of this process should focus on optimizing the mechanical aspects of the setup, such as the precise physical alignment of the rectangular samples when stacked and ensuring a perfectly even pressure distribution applied by the crucible weight. Overall, the CSA approach has proven to be a highly promising and efficient methodology, with further targeted improvements, it holds significant potential to resolve the chalcogen vacancy problem in ultra high vacuum TMD growth.

\section{Acknowledgments}
We acknowledge the financial support from National Science Centre Poland projects no. 2023/49/N/ST11/04125 and 2021/41/B/ST3/04183. 

K.W. and T.T. acknowledge support from the JSPS KAKENHI, Japan (grant numbers 21H05233 and 23H02052) and the World Premier International Research Center Initiative (WPI), MEXT, Japan.

\section{Declaration of interest}
The authors declare that they have no known competing financial interests or personal relationships that could have appeared to influence the work reported in this paper.
%\newpage

\newpage
%\clearpage
\bibliographystyle{physrev3}
%\bibliographystyle{unsrt} 
%\bibliographystyle{elsarticle-num}
%\bibliography{bibliografia_standardized_fixed}

\begin{thebibliography}{10}

\bibitem{wang2012electronics}
Q.~H. Wang, K.~Kalantar-Zadeh, A.~Kis, J.~N. Coleman, and M.~S. Strano,
\newblock {\em Electronics and optoelectronics of two-dimensional transition metal dichalcogenides},
\newblock Nat. Nanotechnol. {\bf 7}, 699 (2012).

\bibitem{Cao_2015}
L.~Cao,
\newblock {\em Two-dimensional transition-metal dichalcogenide materials: Toward an age of atomic-scale photonics},
\newblock MRS Bull. {\bf 40}, 592 (2015).

\bibitem{chen2016optoelectronic}
Y.~Chen, X.~Wang, P.~Wang, H.~Huang, G.~Wu, B.~Tian, Z.~Hong, Y.~Wang, S.~Sun, H.~Shen, J.~Wang, W.~Hu, J.~Sun, X.~Meng, and J.~Chu,
\newblock {\em Optoelectronic properties of few-layer {MoS$_2$} {FET} gated by ferroelectric relaxor polymer},
\newblock ACS Appl. Mater. Interfaces {\bf 8}, 32083 (2016).

\bibitem{RossNatNano2014}
J.~S. Ross, P.~Klement, A.~M. Jones, N.~J. Ghimire, J.~Yan, D.~G. Mandrus, T.~Taniguchi, K.~Watanabe, K.~Kitamura, W.~Yao, D.~H. Cobden, and X.~Xu,
\newblock {\em Electrically tunable excitonic light-emitting diodes based on monolayer {WSe$_2$} {p--n} junctions},
\newblock Nat. Nanotechnol. {\bf 9}, 268 (2014).

\bibitem{Mak2010}
K.~F. Mak, C.~Lee, J.~Hone, J.~Shan, and T.~F. Heinz,
\newblock {\em Atomically thin {MoS$_2$}: A new direct-gap semiconductor},
\newblock Phys. Rev. Lett. {\bf 105}, 136805 (2010).

\bibitem{Splendiani2010}
A.~Splendiani, L.~Sun, Y.~Zhang, T.~Li, J.~Kim, C.-Y. Chim, G.~Galli, and F.~Wang,
\newblock {\em Emerging photoluminescence in monolayer {MoS$_2$}},
\newblock Nano Lett. {\bf 10}, 1271 (2010).

\bibitem{Chernikov2014}
A.~Chernikov, T.~C. Berkelbach, H.~M. Hill, A.~Rigosi, Y.~Li, B.~Aslan, D.~R. Reichman, M.~S. Hybertsen, and T.~F. Heinz,
\newblock {\em Exciton binding energy and nonhydrogenic {Rydberg} series in monolayer {WS$_2$}},
\newblock Phys. Rev. Lett. {\bf 113}, 076802 (2014).

\bibitem{panasci2025gold}
S.~E. Panasci, E.~Schilir{\`o}, F.~Roccaforte, and F.~Giannazzo,
\newblock {\em Gold-assisted exfoliation of large-area monolayer transition metal dichalcogenides: From interface properties to device applications},
\newblock Adv. Funct. Mater. {\bf 35}, 2414532 (2025).

\bibitem{exfoliation_progress}
Y.~Li, G.~Kuang, Z.~Jiao, L.~Yao, and R.~Duan,
\newblock {\em Recent progress on the mechanical exfoliation of {2D} transition metal dichalcogenides},
\newblock Mater. Res. Express {\bf 9}, 122001 (2022).

\bibitem{namgung2015influence}
S.~D. Namgung, S.~Yang, K.~Park, A.-J. Cho, H.~Kim, and J.-Y. Kwon,
\newblock {\em Influence of post-annealing on the off current of {MoS$_2$} field-effect transistors},
\newblock Nanoscale Res. Lett. {\bf 10}, 62 (2015).

\bibitem{NovoselovScience2016}
K.~S. Novoselov, A.~Mishchenko, A.~Carvalho, and A.~H. Castro~Neto,
\newblock {\em {2D} materials and van der {Waals} heterostructures},
\newblock Science {\bf 353}, aac9439 (2016).

\bibitem{LeeAM2012}
Y.-H. Lee, X.-Q. Zhang, W.~Zhang, M.-T. Chang, C.-T. Lin, K.-D. Chang, Y.-C. Yu, J.~T.-W. Wang, C.-S. Chang, L.-J. Li, and T.-W. Lin,
\newblock {\em Synthesis of large-area {MoS$_2$} atomic layers with chemical vapor deposition},
\newblock Adv. Mater. {\bf 24}, 2320 (2012).

\bibitem{LingNL2014}
X.~Ling, Y.-H. Lee, Y.~Lin, W.~Fang, L.~Yu, M.~S. Dresselhaus, and J.~Kong,
\newblock {\em Role of the seeding promoter in {MoS$_2$} growth by chemical vapor deposition},
\newblock Nano Lett. {\bf 14}, 464 (2014).

\bibitem{KangN2015}
K.~Kang, S.~Xie, L.~Huang, Y.~Han, P.~Y. Huang, K.~F. Mak, C.-J. Kim, D.~Muller, and J.~Park,
\newblock {\em High-mobility three-atom-thick semiconducting films with wafer-scale homogeneity},
\newblock Nature {\bf 520}, 656 (2015).

\bibitem{ALD2014N}
L.~K. Tan, B.~Liu, J.~H. Teng, S.~Guo, H.~Y. Low, and K.~P. Loh,
\newblock {\em Atomic layer deposition of a {MoS$_2$} film},
\newblock Nanoscale {\bf 6}, 10584 (2014).

\bibitem{ALDGroven2018}
B.~Groven {\em et~al.},
\newblock {\em Two-dimensional crystal grain size tuning in {WS$_2$} atomic layer deposition: An insight in the nucleation mechanism},
\newblock Chem. Mater. {\bf 30}, 7648 (2018).

\bibitem{Shimada_JSAP_1990}
T.~Shimada, H.~Yamamoto, K.~Saiki, and A.~Koma,
\newblock {\em {RHEED} intensity oscillation during epitaxial growth of layered materials},
\newblock Jpn. J. Appl. Phys. {\bf 29}, L2096 (1990).

\bibitem{Zhang2014NN}
Y.~Zhang {\em et~al.},
\newblock {\em Direct observation of the transition from indirect to direct bandgap in atomically thin epitaxial {MoSe$_2$}},
\newblock Nat. Nanotechnol. {\bf 9}, 111 (2014).

\bibitem{Dau_APL_2017}
M.~T. Dau, C.~Vergnaud, A.~Marty, F.~Rortais, C.~Beign\'{e}, H.~Boukari, E.~Bellet-Amalric, V.~Guigoz, O.~Renault, C.~Alvarez, H.~Okuno, P.~Pochet, and M.~Jamet,
\newblock {\em Millimeter-scale layered {MoSe$_2$} grown on sapphire and evidence for negative magnetoresistance},
\newblock Appl. Phys. Lett. {\bf 110}, 011909 (2017).

\bibitem{Poh_ACSNano_2018}
S.~M. Poh, X.~Zhao, S.~J.~R. Tan, D.~Fu, W.~Fei, L.~Chu, D.~Jiadong, W.~Zhou, S.~J. Pennycook, A.~H. Castro~Neto, and K.~P. Loh,
\newblock {\em Molecular beam epitaxy of highly crystalline {MoSe$_2$} on hexagonal boron nitride},
\newblock ACS Nano {\bf 12}, 7562 (2018).

\bibitem{Shree_2D_2019}
S.~Shree, A.~George, T.~Lehnert, C.~Neumann, M.~Benelajla, C.~Robert, X.~Marie, K.~Watanabe, T.~Taniguchi, U.~Kaiser, B.~Urbaszek, and A.~Turchanin,
\newblock {\em High optical quality of {MoS$_2$} monolayers grown by chemical vapor deposition},
\newblock 2D Mater. {\bf 7}, 015011 (2020).

\bibitem{Delhomme_APL_2019}
A.~Delhomme, G.~Butseraen, B.~Zheng, L.~Marty, V.~Bouchiat, M.~R. Molas, A.~Pan, K.~Watanabe, T.~Taniguchi, A.~Ouerghi, J.~Renard, and C.~Faugeras,
\newblock {\em Magneto-spectroscopy of exciton {Rydberg} states in a {CVD} grown {WSe$_2$} monolayer},
\newblock Appl. Phys. Lett. {\bf 114}, 232104 (2019).

\bibitem{Ajayi_2017}
O.~A. Ajayi, J.~V. Ardelean, G.~D. Shepard, J.~Wang, A.~Antony, T.~Taniguchi, K.~Watanabe, T.~F. Heinz, S.~Strauf, X.-Y. Zhu, and J.~C. Hone,
\newblock {\em Approaching the intrinsic photoluminescence linewidth in transition metal dichalcogenide monolayers},
\newblock 2D Mater. {\bf 4}, 031011 (2017).

\bibitem{encapsulationhBN}
G.-H. Lee, X.~Cui, Y.~D. Kim, G.~Arefe, X.~Zhang, C.-H. Lee, F.~Ye, K.~Watanabe, T.~Taniguchi, P.~Kim, and J.~Hone,
\newblock {\em Highly stable, dual-gated {MoS$_2$} transistors encapsulated by hexagonal boron nitride with gate-controllable contact, resistance, and threshold voltage},
\newblock ACS Nano {\bf 9}, 7019 (2015).

\bibitem{method_rev}
A.~Dhingra, R.~Kumar, O.~P. Thakur, and R.~Pandey,
\newblock {\em Advancements in fabrication, polymorph diversity, heterostructure excitation dynamics, and multifunctional applications of leading {2D}-transition metal dichalcogenides},
\newblock J. Ind. Eng. Chem. {\bf 151}, 40 (2025).

\bibitem{NanolettersWP}
W.~Pacuski {\em et~al.},
\newblock {\em Narrow excitonic lines and large-scale homogeneity of transition-metal dichalcogenide monolayers grown by molecular beam epitaxy on hexagonal boron nitride},
\newblock Nano Lett. {\bf 20}, 3058 (2020).

\bibitem{Ludwiczak2021}
K.~Ludwiczak, A.~K. D\c{a}browska, J.~Binder, M.~Tokarczyk, J.~Iwa\'{n}ski, B.~Kurowska, J.~Turczy\'{n}ski, G.~Kowalski, R.~Bo\.{z}ek, R.~St\c{e}pniewski, W.~Pacuski, and A.~Wysmo{\l}ek,
\newblock {\em Heteroepitaxial growth of high optical quality, wafer-scale van der {Waals} heterostructures},
\newblock ACS Appl. Mater. Interfaces {\bf 13}, 47904 (2021).

\bibitem{Vergnaud2024}
C.~Vergnaud, V.~Tiwari, L.~Ren, T.~Taniguchi, K.~Watanabe, H.~Okuno, I.~Gomes~de Moraes, A.~Marty, C.~Robert, X.~Marie, and M.~Jamet,
\newblock {\em Enhanced optical properties of {MoSe$_2$} grown by molecular beam epitaxy on hexagonal boron nitride},
\newblock Appl. Phys. Lett. {\bf 125}, 053102 (2024).

\bibitem{Ludwiczak2024}
K.~Ludwiczak, A.~K. D\c{a}browska, J.~Kucharek, J.~Rogo\.{z}a, M.~Tokarczyk, R.~Bo\.{z}ek, M.~Gryglas-Borysiewicz, T.~Taniguchi, K.~Watanabe, J.~Binder, W.~Pacuski, and A.~Wysmo{\l}ek,
\newblock {\em Large-area growth of high-optical-quality {MoSe$_2$}/{hBN} heterostructures with tunable charge carrier concentration},
\newblock ACS Appl. Mater. Interfaces {\bf 16}, 49701 (2024).

\bibitem{Kucharek2025}
J.~Kucharek, M.~Raczy\'{n}ski, R.~Bo\.{z}ek, A.~Kaleta, B.~Kurowska, M.~Bilska, S.~Kret, T.~Taniguchi, K.~Watanabe, P.~Kossacki, M.~Goryca, and W.~Pacuski,
\newblock {\em {WSe$_2$} monolayers grown by molecular beam epitaxy on {hBN}},
\newblock Nano Lett. {\bf 25}, 17275 (2025).

\bibitem{ChenWan_Toward}
W.-H. Chen, N.~Kawakami, J.-W. Hsueh, L.-H. Kuo, J.-Y. Chen, T.-W. Liao, C.-N. Kuo, C.-S. Lue, Y.-L. Lai, Y.-J. Hsu, D.-H. Lien, C.~Hu, J.-P. Chou, M.-F. Luo, and C.-L. Lin,
\newblock {\em Toward perfect surfaces of transition metal dichalcogenides with ion bombardment and annealing treatment},
\newblock ACS Appl. Mater. Interfaces {\bf 15}, 16153 (2023).

\bibitem{rekrystalizacja}
R.~Wang, N.~Koch, J.~Martin, and S.~Sadofev,
\newblock {\em Recrystallization of {MBE}-grown {MoS$_2$} monolayers induced by annealing in a chemical vapor deposition furnace},
\newblock Phys. Status Solidi RRL {\bf 17}, 2200476 (2023).

\bibitem{TempWY}
S.~Kim, S.~Hong, and H.~Yoo,
\newblock {\em Control of charge transport properties in molybdenum diselenide field-effect transistors for enhanced noise-margin and inverter characteristics},
\newblock IEEE Trans. Nanotechnol. {\bf 21}, 266 (2022).

\bibitem{KUCHAREK2023107550}
J.~Kucharek, R.~Bo{\.z}ek, and W.~Pacuski,
\newblock {\em Molecular beam epitaxy growth of transition metal dichalcogenide {(Mo,Mn)Se$_2$} on {2D}, {3D} and polycrystalline substrates},
\newblock Mater. Sci. Semicond. Process. {\bf 163}, 107550 (2023).

\bibitem{Tessarek}
C.~Tessarek, C.~Petersen, T.~Grieb, F.~F. Krause, A.~Karg, C.~Habben, A.~Rosenauer, and M.~Eickhoff,
\newblock {\em Confined-space annealing of {2D} transition metal dichalcogenides: Improving properties, material reorganization, and chalcogen exchange},
\newblock APL Mater. {\bf 13}, 061105 (2025).

\bibitem{Lin2026CSA}
L.-M. Lin, J.~Huang, H.~Li, J.-R. Cai, S.-Y. Chen, J.-M. Li, X.-M. Wang, and G.-L. Chen,
\newblock {\em Ambient confined-space annealing for crystallization enhancement and defect passivation in {Sb$_2$S$_3$} thin-film solar cells},
\newblock Nano-Micro Lett. {\bf 18}, 359 (2026).

\bibitem{TANIGUCHI2007525}
T.~Taniguchi and K.~Watanabe,
\newblock {\em Synthesis of high-purity boron nitride single crystals under high pressure by using {Ba--BN} solvent},
\newblock J. Cryst. Growth {\bf 303}, 525 (2007).

\bibitem{Raczynski2025}
M.~Raczy{\'n}ski, J.~Kucharek, K.~Oreszczuk, A.~Rodek, T.~Kazimierczuk, R.~Bo{\.z}ek, T.~Taniguchi, K.~Watanabe, W.~Pacuski, and P.~Kossacki,
\newblock {\em Photoluminescence efficiency of {MBE}-grown {MoSe$_2$} monolayers featuring narrow excitonic lines and diverse grain structures},
\newblock J. Lumin. {\bf 288}, 121576 (2025).

\bibitem{mahjouri2016tailoring}
M.~Mahjouri-Samani {\em et~al.},
\newblock {\em Tailoring vacancies far beyond intrinsic levels changes the carrier type and optical response in monolayer {MoSe$_{2-x}$} crystals},
\newblock Nano Lett. {\bf 16}, 5213 (2016).

\bibitem{Wierzbowski_SR_2017}
J.~Wierzbowski, J.~Klein, F.~Sigger, C.~Straubinger, M.~Kremser, T.~Taniguchi, K.~Watanabe, U.~Wurstbauer, A.~W. Holleitner, M.~Kaniber, K.~M{\"u}ller, and J.~J. Finley,
\newblock {\em Direct exciton emission from atomically thin transition metal dichalcogenide heterostructures near the lifetime limit},
\newblock Sci. Rep. {\bf 7}, 12383 (2017).

\bibitem{mitterreiter2021role}
E.~Mitterreiter {\em et~al.},
\newblock {\em The role of chalcogen vacancies for atomic defect emission in {MoS$_2$}},
\newblock Nat. Commun. {\bf 12}, 3822 (2021).

\bibitem{khalid2024deep}
S.~Khalid, B.~Medasani, J.~L. Lyons, D.~Wickramaratne, and A.~Janotti,
\newblock {\em The deep-acceptor nature of the chalcogen vacancies in {2D} transition-metal dichalcogenides},
\newblock 2D Mater. {\bf 11}, 021001 (2024).

\bibitem{Komsa2017}
H.-P. Komsa and A.~V. Krasheninnikov,
\newblock {\em Engineering the electronic properties of two-dimensional transition metal dichalcogenides by introducing mirror twin boundaries},
\newblock Adv. Electron. Mater. {\bf 3}, 1600468 (2017).

\bibitem{Coelho2018}
P.~M. Coelho, H.-P. Komsa, H.~Coy~Diaz, Y.~Ma, A.~V. Krasheninnikov, and M.~Batzill,
\newblock {\em Post-synthesis modifications of two-dimensional {MoSe$_2$} or {MoTe$_2$} by incorporation of excess metal atoms into the crystal structure},
\newblock ACS Nano {\bf 12}, 3975 (2018).

\bibitem{Ma2017MetallicTG}
Y.~Ma, S.~K. Kolekar, H.~Coy-Diaz, J.~Aprojanz, I.~Miccoli, C.~Tegenkamp, and M.~Batzill,
\newblock {\em Metallic twin grain boundaries embedded in {MoSe$_2$} monolayers grown by molecular beam epitaxy},
\newblock ACS Nano {\bf 11}, 5130 (2017).

\bibitem{zhu2022imaging}
T.~Zhu {\em et~al.},
\newblock {\em Imaging gate-tunable {Tomonaga--Luttinger} liquids in {1H-MoSe$_2$} mirror twin boundaries},
\newblock Nat. Mater. {\bf 21}, 748 (2022).

\bibitem{kim2022free}
B.~Kim {\em et~al.},
\newblock {\em Free trions with near-unity quantum yield in monolayer {MoSe$_2$}},
\newblock ACS Nano {\bf 16}, 140 (2022).

\end{thebibliography}

\end{document}